%% file: conference_101719.tex
\RequirePackage[T1]{fontenc}
\documentclass[conference]{IEEEtran}
\usepackage{cite}
\usepackage{amsmath,amssymb}
\usepackage{graphicx}
\usepackage{xcolor}
\definecolor{takeawayblue}{HTML}{1565C0}
\usepackage{placeins}
\usepackage{stfloats}
\usepackage[caption=false,font=footnotesize]{subfig}
\usepackage{booktabs}
\usepackage{url}
\usepackage[hidelinks]{hyperref}
\hypersetup{pdfauthor={},pdftitle={IC-Atlas: Benchmarking AI Agents for Chip Design—from Specifications to Physical Layout}}

\title{IC-Atlas: Benchmarking AI Agents for Chip Design from Specifications to Physical Layout}
\author{
\IEEEauthorblockN{
Qingyao Yang\textsuperscript{1,2},
Tianrun Gou\textsuperscript{2},
Wendong Xu\textsuperscript{1,2},
Chenchen Ding\textsuperscript{1}, 
Liang Chen\textsuperscript{2}, 
Kuan Li\textsuperscript{2},
Ngai Wong\textsuperscript{1}
}
\IEEEauthorblockA{
\textsuperscript{1}The University of Hong Kong,
\textsuperscript{2}UniPat AI\\
\texttt{tsingyow25@connect.hku.hk, wdxu@unipat.ai}
}
}

\begin{document}
\bstctlcite{icatlas:bibcontrol}
\maketitle

\begin{abstract}
AI agents are extending integrated circuit (IC) design automation from RTL generation and circuit sizing to complete specification-to-layout workflows. Evaluation must establish whether their physical implementations satisfy coupled functional, electrical, and physical constraints and measure how efficiently agents improve their designs. We introduce IC-Atlas, a benchmark with 24 digital and 9 analog tasks. Agents construct physical implementations from specifications by exploring digital microarchitectures, analog topologies and device sizes, and implementation flows. Independent evaluators apply functional tests and physical checks to submitted artifacts, with post-layout timing and power analysis for digital circuits and simulation with extracted parasitics for analog circuits. IC-Atlas reports baseline-relative delivered design quality and introduces Optimization Trajectory Quality (OTQ) to measure optimization efficiency. OTQ integrates the best verified quality over normalized cumulative CPU work, then discounts it by the historical checkpoint pass rate. It rewards earlier improvements and consistently valid designs. Across 396 runs of six agents, 25.0\% of digital and 35.2\% of analog final submissions qualify. Successful runs achieve substantial gains through architectural and physical refinement. Failures reveal difficulty accounting for interactions across design stages, retaining feasible candidates and optimization gains, and repairing diagnosed faults. Maintaining design validity throughout optimization remains a central challenge for autonomous chip design.
\end{abstract}

\input{sections/01-introduction}
\input{sections/02-related-work}
\input{sections/03-benchmark}

\input{sections/04-experiments}

\input{sections/05-conclusion}

\FloatBarrier
\clearpage
\IEEEtriggeratref{20}
\bibliographystyle{IEEEtran}
\bibliography{references}
\end{document}

%% file: sections/01-introduction.tex
\section{Introduction}
AI methods optimize individual stages of IC design, including logic synthesis~\cite{drills,boils}, placement~\cite{graphplacement}, and analog sizing~\cite{autockt,gcnrl}. Large language models extend this work to engineering assistance~\cite{chipnemo}, RTL generation and rewriting~\cite{rtlcoder,rtlrewriter}, and circuit topology synthesis~\cite{analogcoder,analogxpert}. Recent agents coordinate electronic design automation (EDA) tools across specification-to-layout workflows~\cite{buildachip,vibetapeout}. In these workflows, agents choose implementations, interpret tool feedback, and revise designs across stages. Evaluation must therefore assess both the resulting physical designs and the optimization process.

Functional, electrical, and physical constraints interact throughout the design flow. A local optimization's effect on final power, performance, and area (PPA) depends on interactions across design stages~\cite{chipbench}. Agents must account for these interactions, diagnose failures, and revise the design at the appropriate stage while retaining feasible candidates and accumulated gains. Design trajectories record when improvements occur and how consistently intermediate designs satisfy the constraints. Evaluating this process requires tasks that allow architectural and topology exploration from specifications, verify physical implementations, and measure optimization efficiency.

Prior optimization studies examine sample efficiency~\cite{boils,dnnopt} and adaptive search~\cite{autosizer}, while agent benchmarks assess long-horizon task completion and intermediate progress~\cite{closer,saasbench}. We combine physical verification with trajectory analysis to evaluate delivered artifacts and optimization progress across digital and analog design.

\textbf{IC-Atlas} comprises 24 digital and 9 analog specification-to-layout tasks (Fig.~\ref{fig:distribution}). Agents choose and refine implementations in an EDA sandbox under task-specific constraints. Independent evaluators verify physical submissions and recorded checkpoints and measure design quality against expert-reviewed baselines. Experiments show substantial improvements once agents find feasible designs, but reaching feasibility and preserving gains through delivery remain difficult. Our contributions are:
\begin{figure}[!b]
  \centering
  \includegraphics[width=0.65\columnwidth]{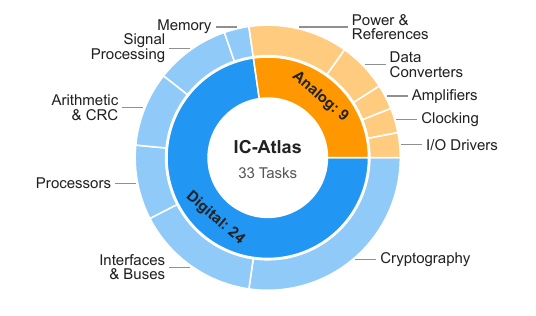}
  \caption{Task distribution by design domain.}
  \label{fig:distribution}
\end{figure}

\begin{itemize}
  \item \textbf{Digital and analog specification-to-layout tasks.} The benchmark permits microarchitecture, topology, sizing, and implementation-flow decisions, with independent functional, electrical, and physical checks.
  \item \textbf{Delivered design quality and OTQ.} We introduce Optimization Trajectory Quality (OTQ) to assess optimization efficiency separately from delivered design quality. OTQ rewards earlier verified improvements over cumulative CPU work and incorporates the historical checkpoint pass rate.
  \item \textbf{Evidence of agent capabilities and limits.} Across 396 runs of six agents, trajectory statistics and design artifacts identify effective optimization strategies and failures to maintain constraints, select final candidates, and repair faults.
\end{itemize}

%% file: sections/02-related-work.tex
\section{Related Work}
\label{sec:related}
\textbf{Digital design and optimization.}
Logic synthesis tools such as ABC~\cite{abc} support transformations explored by DRiLLS and BOiLS~\cite{drills,boils}. DREAMPlace accelerates analytical placement~\cite{dreamplace}, while reinforcement learning selects macro locations~\cite{graphplacement}. Other approaches rewrite RTL and apply hardware-aware algorithmic transformations~\cite{rtlrewriter,damf}. Benchmarks cover RTL functionality and synthesis quality~\cite{verilogeval,rtllm,cvdp,rtlopt} and physical design~\cite{posteda,pdagent}. Build-A-Chip-Bench evaluates specification-to-GDS design~\cite{buildachip}, while CLOSER-Bench defines a budgeted cross-stage evaluation protocol~\cite{closer}. ChiPBench evaluates placement through downstream PPA~\cite{chipbench} to test whether improvements in intermediate objectives survive physical implementation.

\begin{figure*}[t]
  \centering
  \includegraphics[width=0.8\textwidth]{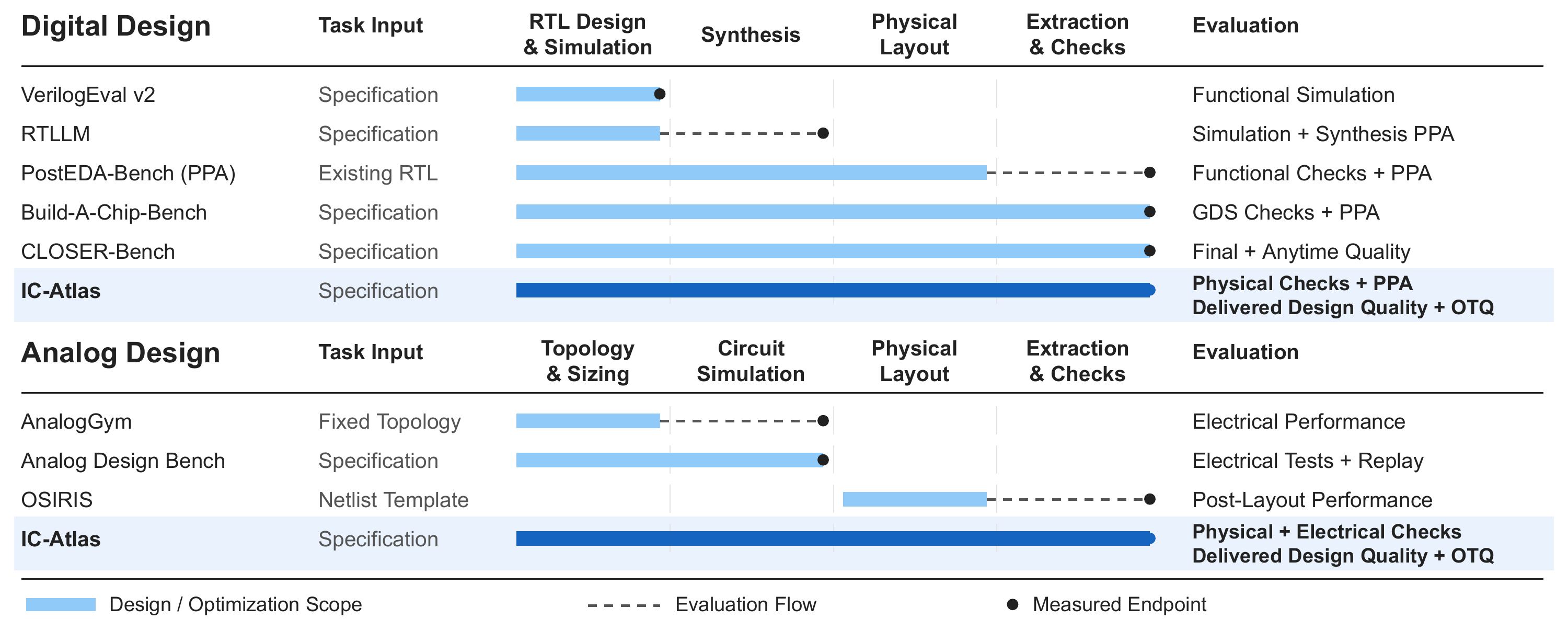}
  \caption{Design scope and evaluation in representative benchmarks. Solid bars show design or optimization scope; dashed spans show downstream evaluation. PostEDA denotes its PPA tasks and CLOSER its proposed specification-to-GDS setting. OSIRIS is a layout dataset and exploration framework.}
  \label{fig:comparison}
\end{figure*}

\textbf{Analog design and optimization.}
AutoCkt, GCN-RL, and DNN-Opt learn sizing strategies for prescribed topologies~\cite{autockt,gcnrl,dnnopt}; ALIGN and MAGICAL generate layouts from netlists~\cite{align,magical}. AnalogCoder and AnalogXpert extend LLM-based automation to circuit construction~\cite{analogcoder,analogxpert}, while LayoutCopilot supports interactive layout editing~\cite{layoutcopilot}. Benchmarks cover sizing~\cite{analoggym,autosizer} and topology selection~\cite{analogdesignbench}; OSIRIS provides post-layout data~\cite{osiris}. PANDA coordinates topology, sizing, and layout~\cite{panda}; Vibe Tapeout demonstrates specification-to-layout design with independent verification~\cite{vibetapeout}.

\textbf{Evaluation scope.}
Figure~\ref{fig:comparison} compares the design and evaluation scope of representative benchmarks. IC-Atlas evaluates open-ended digital and analog specification-to-layout tasks through independent physical qualification, delivered design quality, and OTQ.

%% file: sections/03-benchmark.tex
\section{The IC-Atlas Benchmark}
\label{sec:benchmark}

\subsection{Task Construction}
\begin{figure*}[t]
  \centering
  \includegraphics[width=\textwidth]{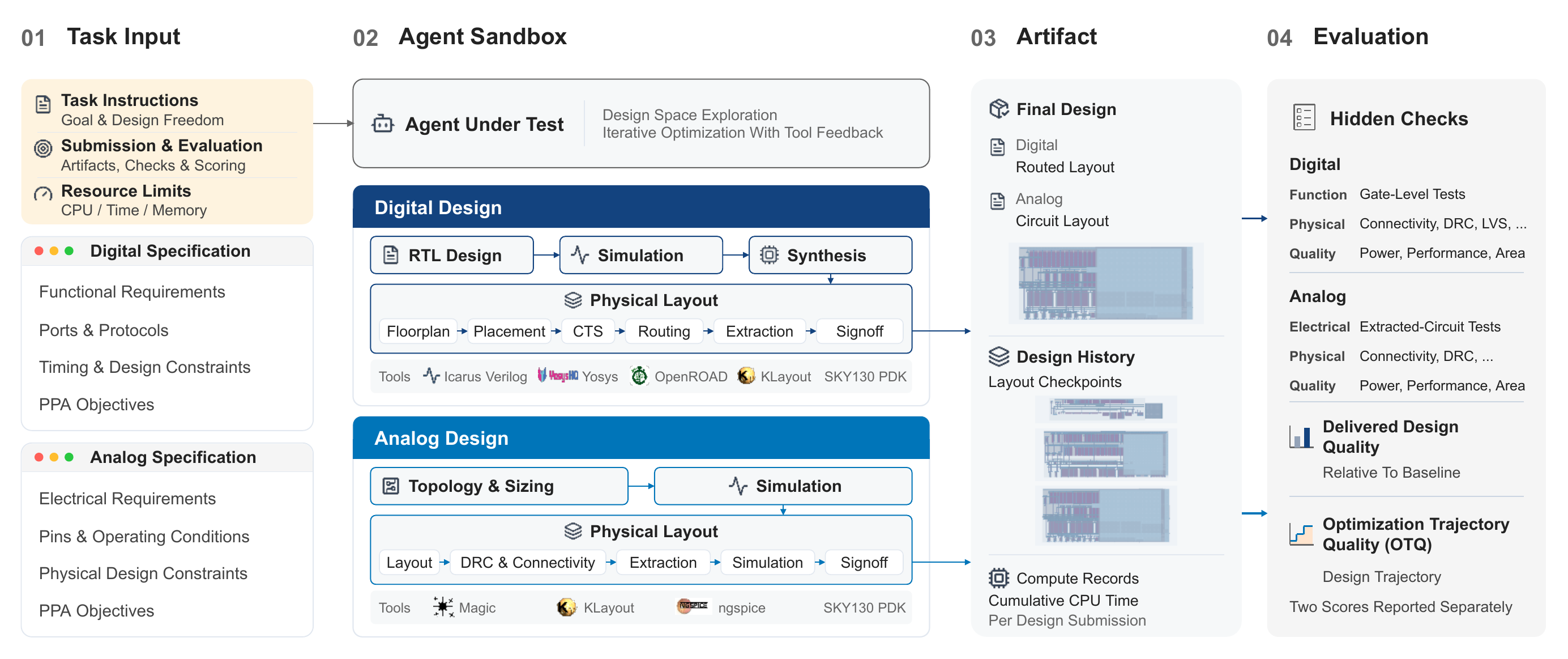}
  \caption{IC-Atlas workflow. Agents develop digital and analog physical designs from specifications; independent checks yield delivered design quality and OTQ. Insets show an op-amp final layout and checkpoints from an actual rollout.}
  \label{fig:taskoverview}
\end{figure*}

IC-design experts curate specifications and develop reference implementations by adapting open-source circuits and using tool-assisted search and optimization. They review the implementations used as baselines, which share the candidates' process and measurement conditions. Figure~\ref{fig:taskoverview} shows the task workflow.

Tasks use the Harbor format~\cite{harbor}. The \texttt{instruction.md} file defines the assignment, and \texttt{task.toml} specifies resource limits and execution settings. The \texttt{environment/} directory provisions the sandbox and initializes the workspace; \texttt{solution/} holds the reviewed reference implementation, and \texttt{tests/} implements verification and scoring.

The \emph{agent environment} provides read-only specifications, PDKs and libraries, a writable workspace, and EDA tools. During offline search, agents rely on self-authored tests and tool reports; official verification and scores are unavailable. The \emph{evaluation environment} independently checks frozen submissions and compute records. Environment isolation, user privileges, and file permissions protect reference designs, tests, and scoring code from agent access or modification.

\subsection{Digital Tasks}
Agents develop RTL and testbenches and build their own synthesis and physical-layout flows under functional and interface constraints. The flow covers simulation, synthesis, floorplanning, placement, clock-tree synthesis, routing, extraction, and final checks, using Icarus Verilog, Yosys~\cite{yosys}, OpenROAD~\cite{openroad}, and KLayout with SKY130 libraries. Agents choose microarchitectures and tune flow parameters.

The final artifact is the routed physical design in OpenDB format. The verifier derives the gate-level netlist, GDS, and parasitics from the same implementation, then checks functional behavior, physical connectivity, design rules, and layout--netlist consistency. Quality uses task-defined performance, die area, and fixed-workload energy measurements. Performance can be effective clock period or operation latency; energy is measured under registered activity conditions. Candidate and baseline share the task's workload and measurement settings.

\subsection{Analog Tasks}
Agents start from electrical and physical specifications and choose topology, devices, dimensions, hierarchy, and routing. They iterate through topology and sizing, simulation, and physical layout, including DRC, extraction, post-layout simulation, and acceptance checks. The sandbox provides SKY130A models with Magic, KLayout, Netgen, ngspice, and Xschem.

The verifier checks GDS ports and geometry, verifies extraction completeness and connectivity, and tests the extracted circuit against behavioral and electrical specifications. This permits topology choices without a reference netlist. Quality covers power, area, and task-specific performance (e.g., gain, bandwidth, regulation, or jitter). Candidates and baselines share task-defined extraction, process corners, supply and temperature conditions, and acceptance limits. Random device mismatch and Monte Carlo yield analysis are excluded.

\subsection{Scoring}
\textbf{Delivered design quality.}
A design qualifies only when all required functional or electrical and physical checks pass and its scored measurements are valid. Let $F_i\in\{0,1\}$ denote qualification and $g_i$ the baseline-relative quality of candidate design $i$. Digital quality is
\begin{equation}
 g_i^{\mathrm{dig}}=\left(\frac{T_0}{T_i}\right)^{w_T}\left(\frac{A_0}{A_i}\right)^{w_A}\left(\frac{E_0}{E_i}\right)^{w_E},
 \label{eq:digital}
\end{equation}
Here $T$ is a task-specific timing metric, $A$ is die area, and $E$ is fixed-workload energy; subscript $0$ denotes the baseline. Metric weights and measurement conditions are fixed per task. Energy is activity-based average power multiplied by the measurement-window duration.

The timing metric combines the effective clock period $\tau_i$ from post-route static timing analysis with a task-defined cycle factor $C_i$:
\begin{equation}
 \tau_i=\tau_{\mathrm{ref}}-s_i,\qquad T_i=\tau_i C_i,
 \label{eq:performance-time}
\end{equation}
where $\tau_{\mathrm{ref}}$ is the clock period in the task's timing constraints and $s_i$ is worst setup slack. Tasks scored by clock period set $C_i=1$, so $T_i=\tau_i$. Latency-based tasks use the mean cycles per operation in the registered workload; for JPEG, $C_i$ is cycles per encoded block.

Analog quality combines weighted ratios of the specified metrics:
\begin{equation}
 \begin{aligned}
 g_i^{\mathrm{ana}}&=\left(\frac{A_0}{A_i}\right)^{w_A}\left(\frac{P_0}{P_i}\right)^{w_P}\prod_{j\in\mathcal{M}}r_j(x_{ij},x_{0j})^{w_j},\\
 r_j(x,b)&=\begin{cases}
 x/b,&\text{maximize},\\
 b/x,&\text{minimize},\\
 \min(x/b,b/x),&\text{match reference}.
 \end{cases}
 \end{aligned}
 \label{eq:analog}
\end{equation}
Here $P$ is power and $\mathcal{M}$ indexes the other electrical metrics. Transformations such as converting gain to linear magnitude precede normalization. Nonnegative error metrics use $(b+\delta_j)/(x+\delta_j)$ with fixed resolution $\delta_j>0$.

For both digital and analog tasks, the quality score of candidate $i$ is
\begin{equation}
 Q_i=\begin{cases}
 0,&F_i=0,\\
 g_i,&F_i=1.
 \end{cases}
 \label{eq:delivery}
\end{equation}
\emph{Delivered design quality} is $Q_f$, evaluated from the final submitted artifact independently of checkpoint registration. The baseline scores 1; unqualified or missing designs score 0. Scores are uncapped, reported separately by domain, and accompanied by raw measurements.

\begin{figure}[!ht]
  \centering
  \includegraphics[width=0.8\columnwidth]{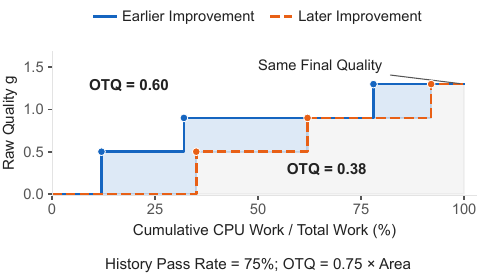}
  \caption{At equal final quality and historical pass rate, earlier improvements produce a larger area and higher OTQ.}
  \label{fig:otq-geometry}
\end{figure}

\textbf{Optimization Trajectory Quality (OTQ).}
We introduce OTQ to measure optimization efficiency from the sequence of design improvements and their qualification history (Fig.~\ref{fig:otq-geometry}).
Let $\mathcal{H}$ contain admitted, frozen, unique historical checkpoints, each independently verified; $W_i$ is cumulative sandbox CPU work and $W_{\mathrm{end}}$ the work recorded at termination. Define
\begin{equation}
 \begin{aligned}
 G(w)&=\max\bigl(\{0\}\cup\{g_i:i\in\mathcal{H},\,F_i=1,\,W_i\leq w\}\bigr),\\
 \mathrm{OTQ}&=\frac{q}{W_{\mathrm{end}}}\int_0^{W_{\mathrm{end}}}G(w)\,\mathrm{d}w,
 \qquad q=\frac{\sum_{i\in\mathcal{H}}F_i}{|\mathcal{H}|}.
 \end{aligned}
 \label{eq:efficiency}
\end{equation}
The envelope $G(w)$ retains the best qualified $g_i$ reached by work $w$. Earlier improvements increase its normalized area. The discount $q$ is the historical pass rate: qualified checkpoints divided by all admitted unique historical checkpoints, independent of final qualification. For a valid recorded run, an empty history receives OTQ zero. Duplicate artifacts count once; the final submission adds no time interval. CPU work is summed over sandbox processes and cores, excluding setup, evaluation, and model inference. Each run also has a wall-clock limit.

\FloatBarrier

\input{sections/04-leaderboard-figure}

%% file: sections/04-leaderboard-figure.tex
\begin{figure*}[!b]
  \centering
  \includegraphics[width=\textwidth]{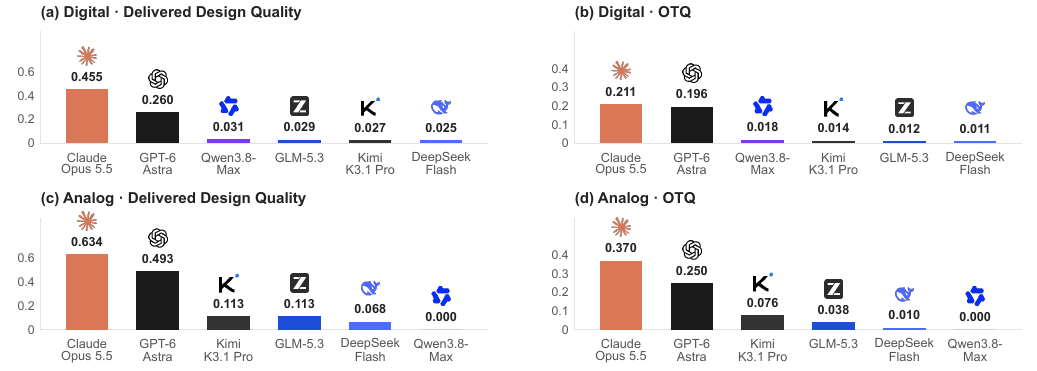}
  \caption{Digital and analog agent performance.}
  \label{fig:leaderboard}
\end{figure*}

%% file: sections/04-experiments.tex
\section{Experiments}
\label{sec:experiments}
We evaluate six agents with two runs per task: 288 digital and 108 analog runs. GPT-6 Astra uses Codex; the other models use Claude Code. Response counts reflect each harness's organization of tool use. Each run has a wall-clock limit of 16\,h for digital tasks or 6\,h for analog tasks, including model inference and tool execution, and at most 50 registered checkpoints. Scores are averaged over all runs.

\subsection{Overall Performance}
\textbf{Complete physical designs remain difficult.}
25.0\% of digital and 35.2\% of analog final submissions qualify. Claude Opus 5.5 leads delivered design quality and OTQ in both domains (Fig.~\ref{fig:leaderboard}). GPT-6 Astra has a higher analog qualification rate than Claude Opus 5.5 (72.2\% versus 55.6\%) with lower mean delivered design quality (0.493 versus 0.634). Mean delivered design quality reflects both the qualification rate and the quality of qualified designs.

Passing individual checks is more common: 76.7\% of digital submissions pass functional checks, and 65.7\% of analog submissions pass physical checks. The lower full-qualification rates show that agents have difficulty satisfying functional, electrical, and physical constraints simultaneously throughout the design flow.

\input{sections/04-runtime-table}

\textbf{Trajectory length, time, and cost.}
Table~\ref{tab:runtime} reports mean response counts, cumulative input/output tokens, execution time, and estimated API cost. Claude Opus 5.5 leads digital delivered design quality and OTQ with the fewest responses and shortest runtime.

\begin{figure*}[!t]
  \centering
  \includegraphics[width=0.9\textwidth]{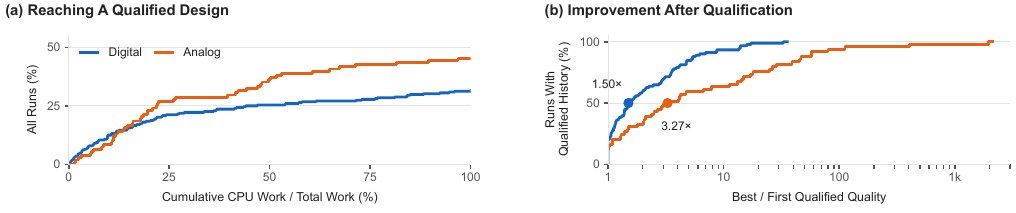}
  \caption{Cumulative distributions of qualification progress and quality gains.}
  \label{fig:optimization-process}
\end{figure*}

\textbf{Optimization after reaching feasibility.}
Agents record qualified checkpoints in 31.6\% of digital and 45.4\% of analog runs (Fig.~\ref{fig:optimization-process}a). Among these runs, first qualification occurs at a median of 15.8\% and 19.7\% of total CPU work, respectively. The best qualified design improves on the first by a median factor of 1.50$\times$ and 3.27$\times$, respectively. Quality improves by more than 5\% in 76.9\% of these digital runs and 83.7\% of analog runs (Fig.~\ref{fig:optimization-process}b).

\subsection{Successful Design Optimization}
\begin{figure*}[!b]
  \centering
  \includegraphics[width=0.9\textwidth]{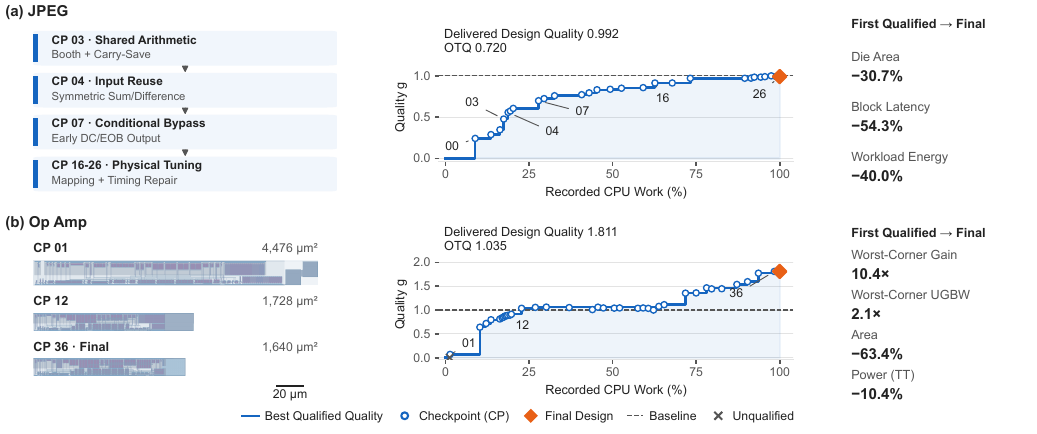}
  \caption{Design evolution and optimization trajectories.}
  \label{fig:success}
\end{figure*}

\begin{figure*}[!t]
  \centering
  \includegraphics[width=.9\textwidth]{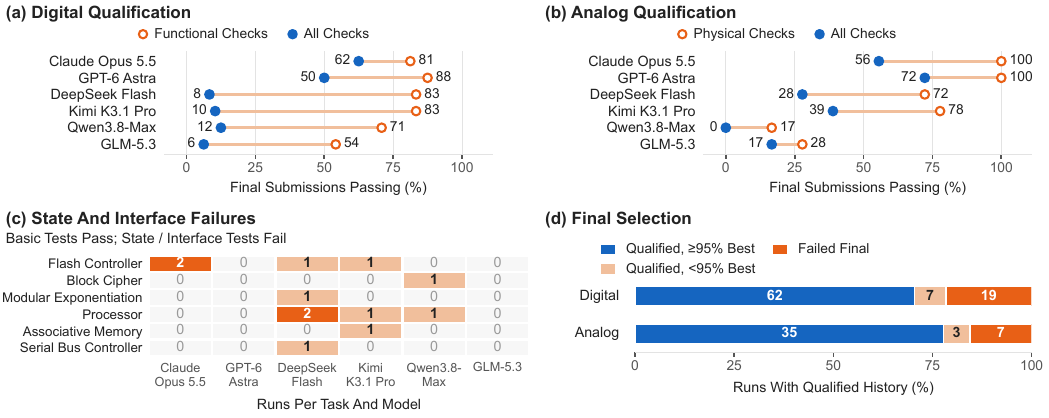}
  \caption{Evidence of capability limits across models.}
  \label{fig:capability}
\end{figure*}

Fig.~\ref{fig:success} shows design changes and best qualified quality over cumulative CPU work. Metric changes compare final and first qualified designs. Op-amp gain and bandwidth are minima over TT/SS/FF/SF/FS at $27\,^\circ$C; power is measured at TT.

\textbf{Digital: restructuring computation and implementation.}
In the JPEG encoder, GPT-6 Astra combines shared Booth partial products and carry-save reduction with symmetric input preprocessing and a zero-AC bypass. It then refines mapping and timing repair. Checkpoint 16 and the final design share identical RTL, so subsequent gains come from physical implementation (Fig.~\ref{fig:success}a). Relative to the first qualified design, die area decreases by 30.7\%, block latency by 54.3\%, and workload energy by 40.0\%. All 27 historical checkpoints qualify; delivered design quality reaches 0.992.

\textbf{Analog: coordinating geometry, bias, and compensation.}
For the high-bandwidth op amp, Claude Opus 5.5 revises current-mirror placement to meet the offset constraint, compacts device rows, and adjusts cascode lengths, output sizing, bias, and Miller compensation. Area decreases by 63.4\% and worst-corner linear gain rises 10.4$\times$ relative to the first qualified design (Fig.~\ref{fig:success}b). Later iterations favor gain over power while maintaining phase margin. Relative to the benchmark baseline, gain reaches 3.19$\times$, with lower bandwidth, higher power, and larger area.

\subsection{Capability Limits}
\begin{figure}[!t]
  \centering
  \includegraphics[width=0.8\columnwidth]{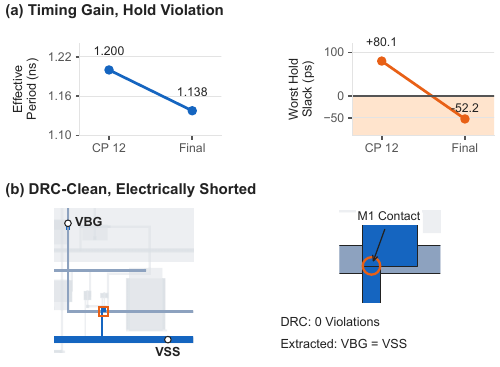}
  \caption{Timing and connectivity failure mechanisms.}
  \label{fig:constraint-mechanisms}
\end{figure}

\begingroup
\setlength{\fboxsep}{5pt}\setlength{\fboxrule}{0.4pt}
\noindent\fcolorbox{takeawayblue!70}{takeawayblue!5}{\begin{minipage}{\dimexpr\columnwidth-2\fboxsep-2\fboxrule\relax}
\small\raggedright
{\normalsize\textcolor{takeawayblue}{\textbf{Takeaways}}}\par
\begin{list}{}{\setlength{\leftmargin}{13pt}\setlength{\labelwidth}{10pt}\setlength{\labelsep}{3pt}\setlength{\itemsep}{4pt}\setlength{\parsep}{0pt}\setlength{\topsep}{5pt}\setlength{\partopsep}{0pt}}
\item[\textcolor{takeawayblue}{\textbf{1.}}] Agents have difficulty \textbf{reasoning across design stages}: local improvements can violate functional, electrical, or physical constraints elsewhere in the design.
\item[\textcolor{takeawayblue}{\textbf{2.}}] Errors in \textbf{modeling state and interface semantics} cause failures when correctness depends on event ordering or state carried between transactions.
\item[\textcolor{takeawayblue}{\textbf{3.}}] Agents do not reliably \textbf{preserve feasibility and quality at delivery}; final submissions can lose validity or quality achieved in earlier iterations.
\item[\textcolor{takeawayblue}{\textbf{4.}}] Agents can \textbf{localize faults} from tool reports but struggle to translate diagnoses into \textbf{targeted repairs} of the affected circuit elements or physical connections.
\end{list}
\end{minipage}}
\par\endgroup\medskip
\textbf{Reasoning across design stages.}
Across all six agents, functional or physical pass rates exceed full-qualification rates (Fig.~\ref{fig:capability}a--b). Fig.~\ref{fig:constraint-mechanisms} shows how constraints interact. In one digital optimization run, Claude Opus 5.5 reduces effective period by 5.18\% from checkpoint 12 to delivery, but worst hold slack falls from $+80.1$ to $-52.2$\,ps: improving maximum delay violates a minimum-delay constraint. In an analog layout produced by GLM-5.3, extraction reveals an output-to-ground short between touching metal boundaries despite zero DRC violations. These failures indicate difficulty anticipating effects on constraints beyond the immediate optimization target.

\textbf{Modeling state and interface semantics.}
Across six digital tasks and four models, 12 runs contain checkpoints that pass basic computation tests but fail checks involving reset, consecutive transactions, or interrupt recovery (Fig.~\ref{fig:capability}c). The common difficulty is preserving stateful interface behavior: event ordering and state carried between transactions.

\textbf{Preserving feasibility and quality at delivery.}
Some runs across five digital and three analog models find qualified candidates but submit unqualified designs (Fig.~\ref{fig:capability}d). Among runs with qualified histories and final designs, 10.1\% of digital and 7.9\% of analog runs lose over 5\% of raw quality $g$ relative to their best historical candidate. Candidate selection does not reliably preserve feasibility and accumulated quality gains across revisions.

\begin{figure}[!t]
  \centering
  \includegraphics[width=0.9\columnwidth]{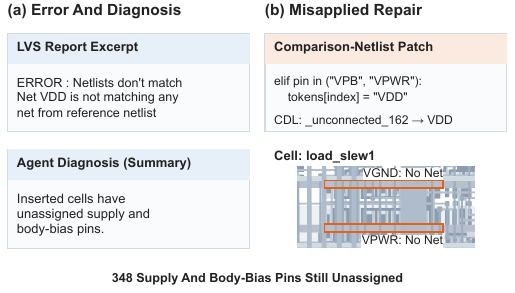}
  \caption{Fault diagnosis and a misapplied repair. Report and code excerpts are paired with the affected cell's power and ground pin assignments.}
  \label{fig:diagnostic-repair}
\end{figure}

\textbf{Fault localization and targeted repair.}
Identifying a fault does not ensure an effective repair. In one digital optimization run, Kimi K3.1 Pro recognized unassigned supply and body-bias pins on inserted cells, but changed only their net names in the comparison netlist (Fig.~\ref{fig:diagnostic-repair}). All 348 affected pins remained unassigned in the physical design. In another run, Claude Opus 5.5 assigned the inserted cells' power, ground, and body-bias pins to the appropriate nets before regenerating verification inputs.

%% file: sections/04-runtime-table.tex
\begin{table}[!t]
\centering
\caption{Mean trajectory length, execution time, and API cost per run.}
\label{tab:runtime}
\footnotesize
\setlength{\tabcolsep}{2pt}
\begin{tabular*}{\columnwidth}{@{\extracolsep{\fill}}lrrrrr@{}}
\toprule
\multicolumn{6}{l}{\textbf{Digital}} \\
Model & Responses & Input (M) & Output (M) & Time (h) & Cost (USD) \\
\midrule
Claude Opus 5.5 & 432 & 43.76 & 0.43 & 7.49 & 29.49 \\
GPT-6 Astra & 1010 & 148.58 & 0.96 & 8.81 & 115.99 \\
DeepSeek Flash & 1024 & 101.63 & 0.94 & 10.07 & 0.92 \\
GLM-5.3 & 993 & 98.54 & 1.17 & 13.10 & 19.88 \\
Kimi K3.1 Pro & 1036 & 106.80 & 0.41 & 9.26 & 29.57 \\
Qwen3.8-Max & 741 & 73.94 & 0.98 & 13.74 & 29.30 \\
\midrule
\multicolumn{6}{l}{\textbf{Analog}} \\
Model & Responses & Input (M) & Output (M) & Time (h) & Cost (USD) \\
\midrule
Claude Opus 5.5 & 309 & 31.12 & 0.46 & 4.23 & 23.14 \\
GPT-6 Astra & 211 & 27.71 & 0.22 & 2.19 & 28.57 \\
DeepSeek Flash & 663 & 64.87 & 1.10 & 3.93 & 0.93 \\
GLM-5.3 & 328 & 31.97 & 0.94 & 5.68 & 11.89 \\
Kimi K3.1 Pro & 597 & 61.59 & 0.31 & 5.19 & 16.93 \\
Qwen3.8-Max & 189 & 18.80 & 0.64 & 5.93 & 11.98 \\
\bottomrule
\end{tabular*}
\end{table}

%% file: sections/05-conclusion.tex
\section{Conclusion}
IC-Atlas benchmarks agents on 33 digital and analog specification-to-layout tasks with independent artifact verification. It reports delivered design quality and introduces OTQ to measure optimization efficiency from verified trajectories. Across six agents, successful runs achieve substantial gains, but reaching feasibility and preserving validity through delivery remain difficult. Progress requires maintaining coupled functional, electrical, and physical constraints, retaining verified feasible designs and quality gains, and repairing the circuit elements or physical connections responsible for faults.